\documentclass[twocolumn]{aastex631}

\begin{document}

\title{TEMPLATES: A Highly Magnified Point-Like Source with Significant Flux Asymmetry at z=1.6}

\author[0009-0005-6401-5329]{Yashpranav Sairam}
\altaffiliation{These authors contributed equally to this work}
\affiliation{Department of Physics \& Astronomy, The University of Western Ontario, London, ON N6A 3K7, Canada}

\author[0009-0005-1043-0615]{Athish Thiruvengadam}
\altaffiliation{These authors contributed equally to this work}
\affiliation{Institute of Physics, École Polytechnique Fédérale de Lausanne (EPFL), CH-1015 Lausanne, Switzerland}

\author[0000-0003-1815-0114]{Brian Welch}
\affiliation{International Space Science Institute, Hallerstrasse 6, 3012 Bern, Switzerland}

\author[0009-0002-8775-5299]{Emma Lundqvist}
\affiliation{Department of Astronomy, Stockholm University, Oskar Klein Centre, AlbaNova University Centre, 106 91 Stockholm, Sweden}

\author[0000-0003-1096-2636]{Erik Zackrisson}
\affiliation{Observational Astrophysics, Department of Physics and Astronomy, Uppsala University, Box 524, SE-751 20 Uppsala, Sweden}

\author[0000-0002-7559-0864]{Keren Sharon}
\affiliation{Department of Astronomy, University of Michigan, 1085 S. University Ave., Ann Arbor, MI 48109, USA}

\author[0000-0002-7627-6551]{Jane R. Rigby}
\affiliation{Astrophysics Science Division, Code 660, NASA Goddard Space Flight Center, 8800 Greenbelt Rd., Greenbelt, MD 20771, USA}

\author[0000-0001-7192-3871]{Joaquin Vieira}
\affiliation{Department of Astronomy, University of Illinois Urbana-Champaign, 1002 West Green St., Urbana, IL 61801, USA}
\affiliation{Department of Physics, University of Illinois Urbana-Champaign, 1110 West Green St., Urbana, IL 61801, USA} 
\affiliation{Center for AstroPhysical Surveys, National Center for Supercomputing Applications, 1205 West Clark Street, Urbana, IL 61801, USA}

\author[0000-0003-1370-5010]{Michael D. Gladders}
\affiliation{Kavli Institute for Cosmological Physics, University of Chicago, 5640 South Ellis Ave., Chicago, IL 60637, USA}

\author[0000-0001-5097-6755]{Michael K. Florian}
\affiliation{Steward Observatory, University of Arizona, 933 North Cherry Ave., Tucson, AZ 85721, USA}

\author[0000-0002-3475-7648]{Gourav Khullar}
\affiliation{Department of Astronomy, University of Washington, Physics-Astronomy Building, Box 351580, Seattle, WA 98195-1700, USA}
\affiliation{eScience Institute, University of Washington, Physics-Astronomy Building, Box 351580, Seattle, WA 98195-1700, USA}

\author[0000-0001-7610-5544]{David Vizgan}
\affiliation{Department of Astronomy, University of Illinois Urbana-Champaign, 1002 West Green St., Urbana, IL 61801, USA}

\author[0000-0003-1074-4807]{Matthew B. Bayliss}
\affiliation{Department of Physics, University of Cincinnati, Cincinnati, OH 45221, USA}

\author[0000-0003-2200-5606]{Håkon Dahle}
\affiliation{Institute of Theoretical Astrophysics, University of Oslo, P.O. Box 1029, Blindern, NO-0315 Oslo, Norway}

\author[0000-0001-7946-557X]{Kedar A. Phadke}	\affiliation{Department of Astronomy, University of Illinois Urbana-Champaign, 1002 West Green St., Urbana, IL 61801, USA}
\affiliation{Center for AstroPhysical Surveys, National Center for Supercomputing Applications, 1205 West Clark Street, Urbana, IL 61801, USA}

\author[0000-0002-6290-3198]{Manuel Aravena}	\affiliation{Instituto de Estudios Astrof\'{\i}sicos, Facultad de Ingenier\'{\i}a y Ciencias, Universidad Diego Portales, Avenida Ej\'ercito Libertador 441, Santiago, Chile. [C\'odigo Postal 8370191]}



\begin{abstract}
    We report the discovery of a highly magnified point source at $z=1.6045$ behind the strongly lensed galaxy cluster SGAS J1226+2149 using multiband James Webb Space Telescope (JWST) NIRCam observations. We observe an image and counter-image with a flux asymmetry of $\sim 2\times$ in the best-measured F150W filter. We perform stellar and star cluster SED modeling alongside a microlensing analysis using intra-cluster light measurements. Stellar SED fitting yields an effective temperature of $T_\mathrm{eff} = 5000^{+500}_{-250}~\mathrm{K}$, with a magnified luminosity $\log(\mu L_{bol}/L_\odot) = 9.11^{+0.04}_{-0.02}$. With an average model magnification of $\mu \sim 370$, this predicts toward a massive star of $M_* \approx 150M_{\odot}$, whereas higher magnifications ($\mu > 2000$) could correspond to a star in the $50-80 M_{\odot}$ range, however with a $1-5\%$ chance. Alternatively, star cluster SEDs indicate a demagnified stellar mass of $6.44^{+0.08}_{-0.13} \lesssim \log(M_\star / M_\odot) \lesssim 6.60^{+0.11}_{-0.13}$ and metallicities of $0.04^{+0.08}_{-0.03} \lesssim Z / Z_\odot \lesssim 0.08^{+0.12}_{-0.05}$, where flux asymmetry could be driven by microlensing or dark matter subhaloes. The calculated surface mass density $0.9-2.0 \times 10^{5}M_{\odot}$ has been observed in both young massive star clusters and globular clusters, albeit in the higher end. Finally, we examine a hybrid scenario combining star cluster light with a temporarily boosted lensed star providing half the total flux, which lowers the required luminosity constraint to $\log{(\mu L_{\rm bol}/L_{\odot}}) = 8.81$, which increases our likelihood of a star in the range $M_{*} \in (50M_{\odot}, 80M_{\odot})$ to $8\%-21\%$.
\end{abstract}



\section{Introduction} \label{sec:intro}

Galaxy clusters can serve as powerful tools to study the early universe, magnifying the light of faint background galaxies as bright arcs along the caustic curve. These highly magnified galactic arcs can provide insight into the specific structure of individual point sources within the lensed regime by using photometric measurements and lensing schemes to characterize the astrophysical structure of the point source \citep{Miralda-Escude_1991}. 
Occasionally, a star will cross the caustic curve to produce a pair of images known as a Caustic Crossing Event (CCE). 
The pair of images will approach the critical curve, reach peak brightness, and finally merge and disappear. It is possible to examine these lensed structures using a strong lensing and microlensing framework to probe galactic clusters and intra-cluster stars, respectively \citep{Li2025_CosmicHorseshoe}.

Assuming a smooth mass distribution for the galaxy cluster, the magnification can theoretically be infinitely large for a point source. However, there are several physical factors that can constrain the peak magnification. The most important among these is the corrugation of the underlying caustic network due to the presence of microlenses in the form of the intra-cluster stars, which are bound to the galaxy cluster as a whole rather than a single member galaxy \citep{blandford_and_hogg_1996}. They form the faint glow of the intra-cluster light (ICL), which has been difficult to measure from ground-based observatories, and requires long exposures under ideal weather conditions. JWST, with its exceptional sensitivity in the infrared, offers the opportunity to study the stellar population of the ICL and its effect on the overall magnification of the lensed object. Microlenses also introduce flux variations as background sources move relative to the foreground lenses. Microlensing increases the area on the image plane over which these events occur and therefore the frequency with which these background stars are magnified \citep{2017ApJ...850...49V}. The variability makes it easier to identify such events by comparing images across multiple epochs.

\begin{figure}
    \centering
    \includegraphics[width=\linewidth]{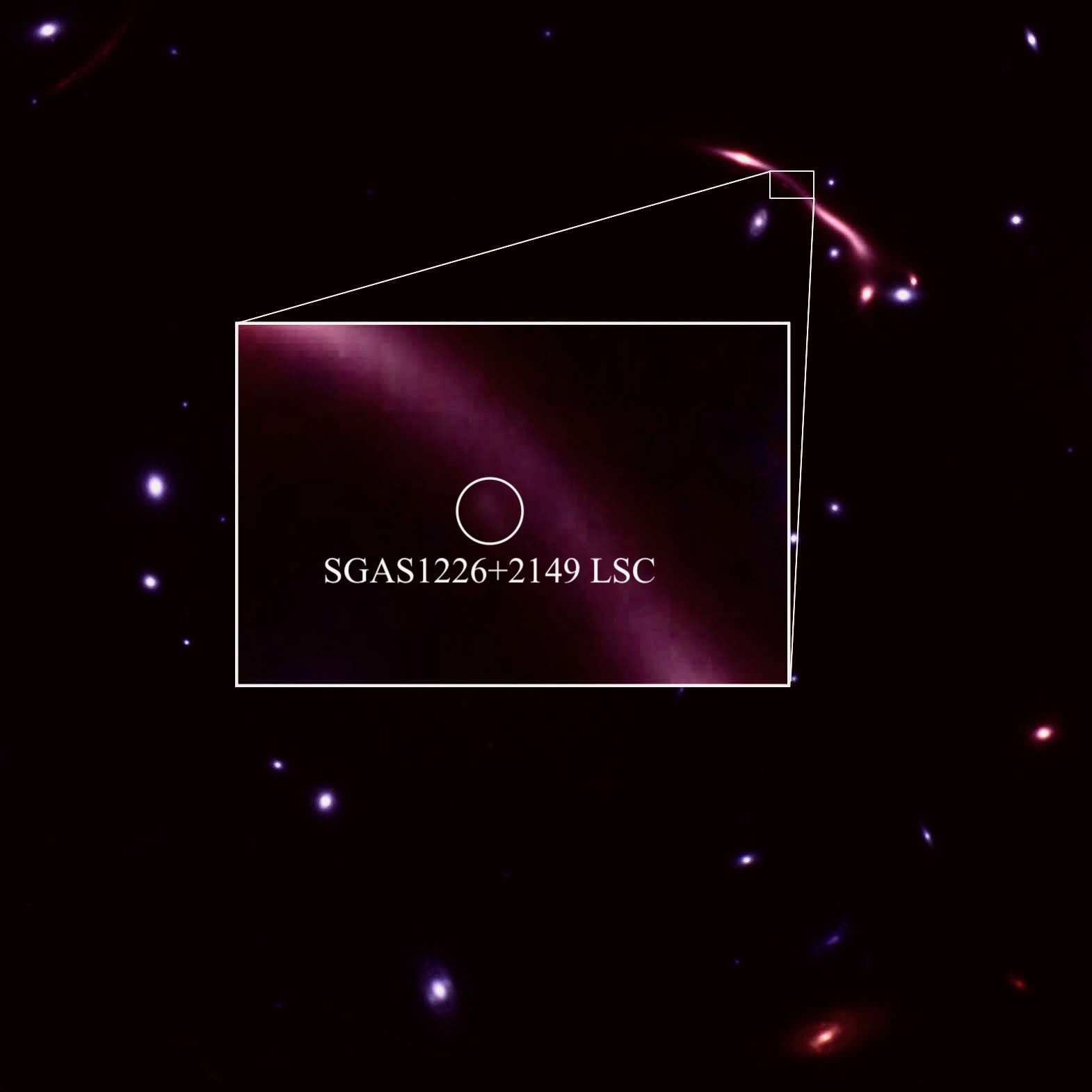}
    \caption{Color image representation of the lensed galaxy cluster SGAS1226+2149 from JWST NIRCam observations, where the red, green, and blue channels were the F444W, F200W, and F115W filters, respectively. We highlight the point source near the lensed arc that is being examined, and label this SGAS1226+2149 LSC (lensed stellar candidate).}
    \label{fig:True_Color_Image}
\end{figure}

It is well-established in the literature that lensed stars at a redshift $z \gtrsim 1$ can be observed when strongly lensed by foreground galaxy clusters. The first such observation at cosmological scales was that of Icarus at redshift $z=1.49$ in the MACS J1149 field using the Hubble Space Telescope (HST) by studying flux variability induced by microlensing \citep{first_lensed_star}.
This was followed by a series of discoveries using archival and multi-epoch imaging by studying variability in galaxy clusters fields with HST and later JWST \citep[e.g.,][]{2019ApJ...880...58K, 2019ApJ...881....8C, 2018NatAs...2..324R}. Recently, the Flashlights survey endeavored to create a statistical sample of massive stars using the same principle with the goal of constraining the upper end of the Initial Mass Function \citep{2022arXiv221102670K}. However, stars need not only be found from flux variability. The farthest observation, a massive star dubbed `Earendel' at $z=6.2$ in the `Sunrise Arc', was initially found due to its proximity to the critical curve \citep{2022Natur.603..815W}. Other high-redshift candidates have been found using similar methods, again in both HST and JWST \citep{2023ApJ...944L...6M, 2022A&A...665A.134D}. Since these candidates have no known variability, it is important to also consider the possibility that they may be star clusters. Additionally, when variability is inconclusive, we need to consider the presence of a lensing perturber or dark matter halos \citep{2024ApJ...961..200W, 2023A&A...679A..31D}.

The James Webb Space Telescope (JWST) has already proven to be beneficial in this field within a few years of its launch. One of the main goals of the telescope is to detect the first stars and galaxies \citep{2006SSRv..123..485G}. JWST's unmatched sensitivity allows us to study previously discovered lensed stars in greater detail \citep{2022ApJ...940L...1W}. Its superior light-gathering power allows us to push lensed star observations into high redshifts \citep{2023ApJ...944L...6M}, while also enabling the detection of a multitude of stars in a single lensed galaxy at lower redshifts \citep{2024arXiv240408045F}. Finally, its extended wavelength coverage also facilitates the investigation of a greater diversity of stars such as `Quyllur', the 
first red supergiant at cosmological scales \citep{2023A&A...672A...3D}. Although all of the above-mentioned observations were made with JWST's Near-InfraRed Camera (NIRCam), there has also been an observation with the 
Near-InfraRed Spectrograph (NIRSpec) that provided a detailed spectrum for a binary star system \citep{2024MNRAS.527L...7F}. JWST will play an important role in the study of these objects in the hopes of eventually detecting a Population III star \citep{2024MNRAS.533.2727Z}.

In this paper, we examine a lensed stellar candidate (LSC) likely part of a lensed galaxy at spectroscopic redshift $z=1.6045$ \citep{lensed_galaxy_redshift} behind the strongly lensed galactic cluster SGAS 1226+2149. The position of the lensed stellar candidate is $(\text{R.A.}, \text{decl.}) =(12^{\text{h}}26^{\text{m}}50^{\text{s}}.32, +21^{\circ}50'09''.1)$. In Section \ref{sec:data}, we describe the multiband NIRCam observational data and the data reduction methods applied. In Section \ref{sec:methodology}, we present the photometric flux measurements and model Stellar and Star Cluster SEDs. Additionally, we study the extent of microlensing by calculating the microlens surface mass density and macro-model magnification. In Section \ref{sec:results&discussions}, we present the results of the photometric and microlensing analysis and discuss their implications. We discuss 3 possible scenarios for the observation: a lensed star, star cluster light with a crossing lensed star, or a star cluster, and provide supporting evidence for each. Finally, in Section \ref{sec:conclusions}, we highlight future extensions for research based on our results and further observations that can help characterize the lensed object, such as multiple epoch observations to look for variability in the lensed object.

Throughout the paper, we assume a standard flat $\Lambda$CDM cosmology, with omega matter $\Omega_{M}=0.3$ and the Hubble constant $H_{0} = 70 \text{ km s}^{-1} \text{ Mpc}^{-1}$.

\section{Data} \label{sec:data}

We analyze JWST NIRCam \citep{Rieke2023NIRCam} imaging taken as part of the TEMPLATES Early Release Science program (PID 1355, PI: Rigby, co-PI: Viera). TEMPLATES obtained imaging and spectroscopy of four strongly lensed galaxies \citep{Rigby2025TEMPLATES}. One of those targets (SGAS1226+2152) is lensed by a complex foreground galaxy cluster with two primary lensing cores \citep{sharon_2022}. The NIRCam imaging covers both lensing cores, and here we analyze the southern core, SGAS1226+2149. 

Six wide-band filters are available for SGAS1226+2149 (F115W, F150W, F200W, F277W, F356W, and F444W). Each filter was observed for a total exposure time of 290 seconds. We follow the data reduction process described in \cite{Rigby2025TEMPLATES}. We apply a custom destriping algorithm to remove $1/f$ noise in the level 2a data products. The data are then processed using the standard JWST pipeline (version 1.11.0), and aligned to Gaia DR3 astrometry. Figure \ref{fig:True_Color_Image} shows a color image of the SGAS1226+2149 cluster core, with the lensed stellar candidate highlighted. 

SGAS1226+2149 was observed with HST/ACS in the F606W and F814W filters as well \citep[see][]{Tejos2021}. We visually inspected these data and did not find a point-like source at the location of the the LSC analyzed in this work. However the short exposure times of this HST data (1200 seconds for F606W and 1440 seconds for F814W) indicate that the LSC would be below the detection threshold of these observations. We therefore do not use this HST data in our analysis, and concentrate only on the deeper and higher-resolution JWST imaging.

\section{Methodology} \label{sec:methodology}

In Section \ref{subsec:photometry} we introduce the photometric measurement methodology and how the photometric fluxes were measured. Section \ref{subsubsec:centroid} then highlights the steps taken to distinguish the center point of the lensed stellar candidate's flux measurements from the flux from the arc itself, to ensure the flux measurements were not inclusive of the light from the lensed galaxy. In Section \ref{subsec:SED} we apply these measurements to galactic (Section \ref{subsubsec:galacticSED}) and stellar (Section \ref{subsubsec:stellarSED}) spectral energy distributions (SEDs). In Section \ref{sec:mag_pdf}, we study the effect of microlensing on the event by calculating microlens surface mass density (Section \ref{subsec:surface_mass_density}) and macro-model magnification (Section \ref{subsec:mag_calc}).

\subsection{ \textit{ }\textit{Photometry}
} \label{subsec:photometry}

\begin{figure} 
    \centering
    \includegraphics[width=\linewidth]
    {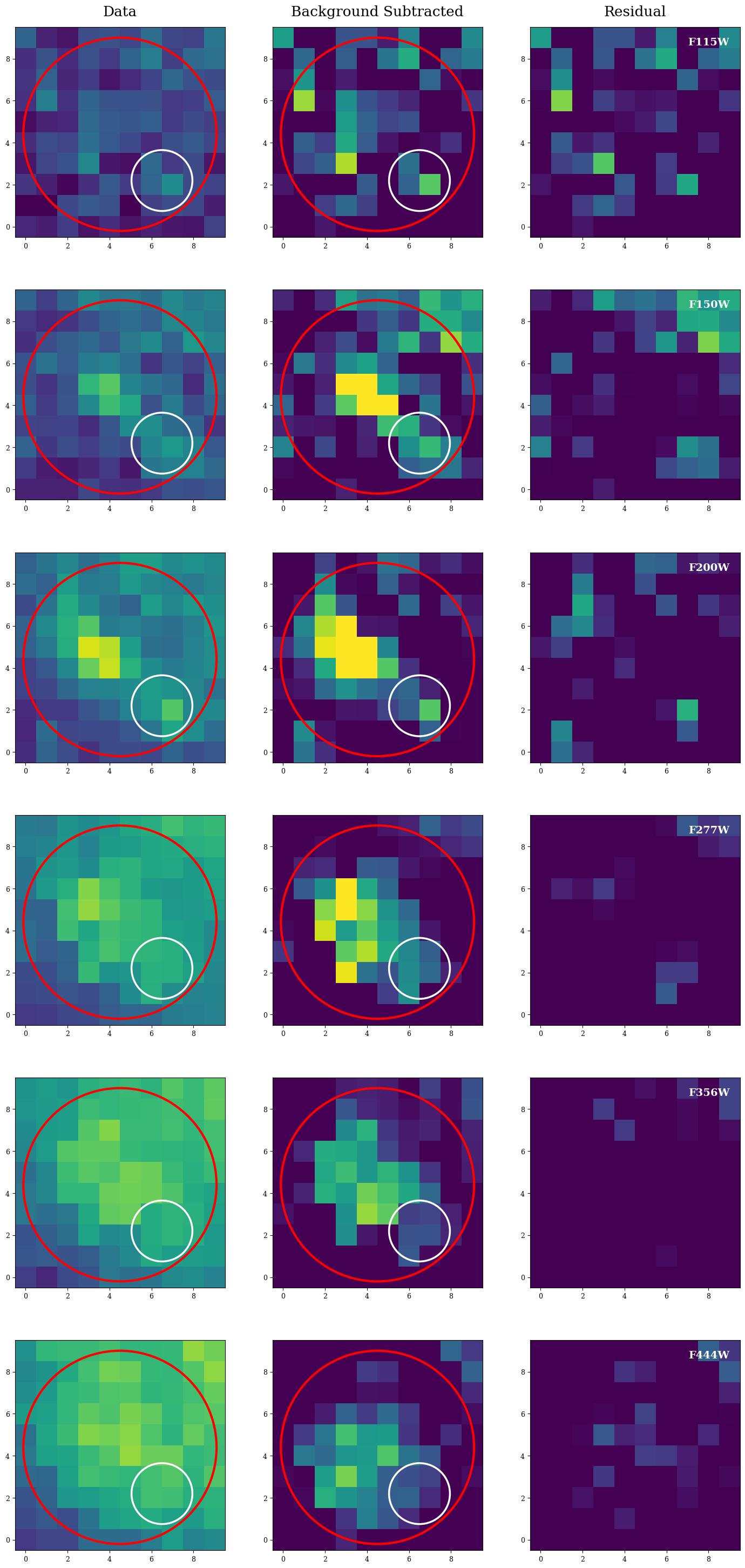}
    \caption{SGAS1226+2149's lensed stellar candidate (LSC) brightest central peak region cutout is highlighted in each filter. We select a $10 \times 10$ pixel cutout region for only the lensed stellar candidate in each of the filters. The first column represents the raw cutout region. The second column shows the data after the background is subtracted from the data, which was done by estimating the local background behind the identified point source, then subtracting it from the image cutout, leaving only the LSC's light. The white circle highlights the ``Tail''-like, faint source. The larger, red circle highlights the primary image location. Finally, the third column shows the residual of the raw data subtracted by the background-subtracted image.}
    \label{fig: Model_vs_Residual}
\end{figure}

Prior to photometric analysis, we first use the Gaussian Point Spread Function (PSF) as provided by the JWST NIRCam User Documentation \footnote{https://jwst-docs.stsci.edu/jwst-near-infrared-camera/nircam-performance/nircam-point-spread-functions} to identify the primary central peak of the PSF, and build the effective Point Spread Function (ePSF) for use with our JWST NIRCam observations. Using the multiband observations in the six filters from JWST's NIRCam, we are able to determine the photometric flux. To ensure accurate photometric measurements, we chose a specific field of view to encompass only SGAS1226+2149, and ensure other potential objects were not part of the flux measurements. This is essential for applying SED models and probing the physical features of the point source to accurately characterize the point source \citep{Iyer_Pacifici_Calistro-Rivera_Lovell_2025}. As seen in Figure \ref{fig: Model_vs_Residual}, a specific crop of $10 \times 10$ pixels was used to center the flux measurements on the point source itself. After cropping the same section of the image for each filter, we fit the ePSF model, scaled in amplitude and centered on the source, to the the $10 \times 10$ pixel cutout to measure the point-source's flux. We further determine the errors for the photometric flux values as obtained from the circular ePSF photometry.

The regions highlighted in Figure \ref{fig: Model_vs_Residual} identify the central peak as SGAS1226+2149's lensed stellar candidate. It was essential to center SGAS1226’s brightest central point as the primary focus for the field of view given by our $10 \times 10$ pixel cutout. Figure \ref{fig: Model_vs_Residual} presents the identifiable central figure in the filters and the exact regions for photometric measurements. The low photometric resolution in the F115W filter implies a low signal-to-noise ratio (SNR) of the point source.

The background-subtracted plots, the middle column in Figure \ref{fig: Model_vs_Residual}, highlight the selection for the fixed circular aperture and final photometric flux measurements. This was necessary as it reduces any noise in the initial observations by utilizing the ePSF and background subtraction for noise reduction. We further identify a ``Tail'' feature, which we interpret as a faint point source oriented below the main source, denoted the central feature. The tail feature was selected through visual inspection in the F150W and F200W background subtracted images, where there is a pixel peak to the bottom right of the ``Central'' feature which we centered the cutout on. This ``Tail'' is shown in Figure \ref{fig: Model_vs_Residual} with a white circle, and we conduct a photometric analysis with this point source to ensure its signal does not obscure the central point source. Our final photometric fluxes and their respective errors are presented in Table \ref{tab:phot_fluxes_uJy}.

\begin{table*}[t]
\centering
\renewcommand{\arraystretch}{1.2}
\begin{tabular}{lcccccc}
\hline\hline
 & F115W & F150W & F200W & F277W & F356W & F444W \\
\hline
Flux [$\mu$Jy] (Central) & $0.037 \pm 0.011$ & $0.110 \pm 0.011$ & $0.146 \pm 0.011$ & $0.155 \pm 0.014$ & $0.162 \pm 0.012$ & $0.163 \pm 0.016$ \\
Flux [$\mu$Jy] (Tail)    & $0.012 \pm 0.013$ & $0.054 \pm 0.014$ & $0.033 \pm 0.018$ & $0.118 \pm 0.054$ & $0.146 \pm 0.052$ & --- \\
\hline
\end{tabular}
\caption{Photometric fluxes for the ``Central'' and ``Tail'' features in each filter, expressed in $\mu$Jy. The ``Tail'' feature was unresolvable in the F444W filter.}
\label{tab:phot_fluxes_uJy}
\end{table*}

\subsubsection{Photometric Field of View Verification} \label{subsubsec:centroid}

An important consideration for photometric analysis was using an appropriate field of view for the photometric flux measurements. The point source is part of a lensed arc, which may introduce other features into the flux measurements. In Figure \ref{fig: Model_vs_Residual}, it may be argued that the photometric measurements were a result of two merged images. To ensure that we measure the same image, we collect the photometric results for both the point source combined with the ``Tail'' feature and without it. We employed the same steps as in Section \ref{subsec:photometry}, but now add two circular apertures for photometric measurements, where one aperture is the ``Central'' feature, and another is the ``Tail'' feature. This method allows us to quantitatively examine whether this is a separate feature or the same feature that appears to be lensed. These results are highlighted in Table \ref{tab:phot_fluxes_uJy}. We notice in these measurements that the ``Tail'' feature is less resolved in the redder filters, while in the bluer filters it still appears to be its own separate feature from the central feature.

Table \ref{tab:phot_fluxes_uJy} highlights that the F115W filter has the lowest photometric SNR measurement at $\sim4\sigma$, whereas the other filters had a range between $\sim8$--$15\,\sigma$. Testing the SED fits with this filter removed produced consistent results. Therefore, we present the results with all six filters. 

\subsection{   \textit{ }\textit{Spectral Energy Distribution (SED) Modeling}
} \label{subsec:SED}

We explore two hypotheses in probing the nature of the point-source SED modeling. We first fit a single-burst and delayed tau stellar population model to examine the object as a star cluster. We then use stellar SED fits to probe the object as a lensed stellar candidate instead. 

\begin{figure}[ht]
\centering
\includegraphics[width=\columnwidth]{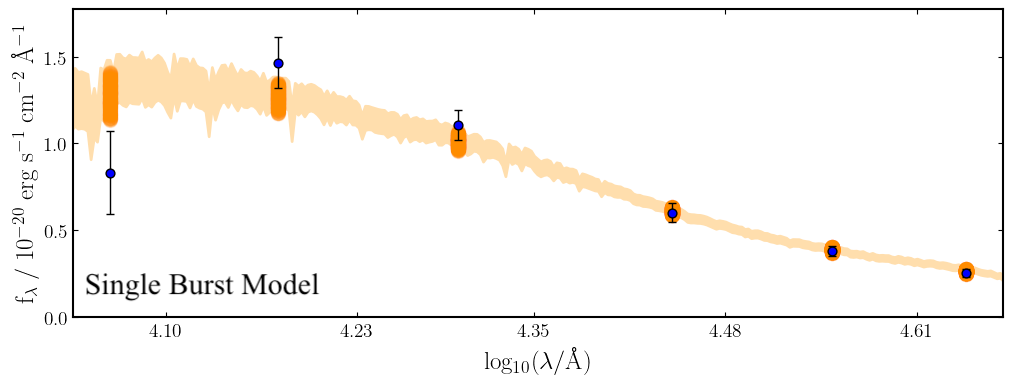}

\vspace{0.4cm} 

\includegraphics[width=\columnwidth]{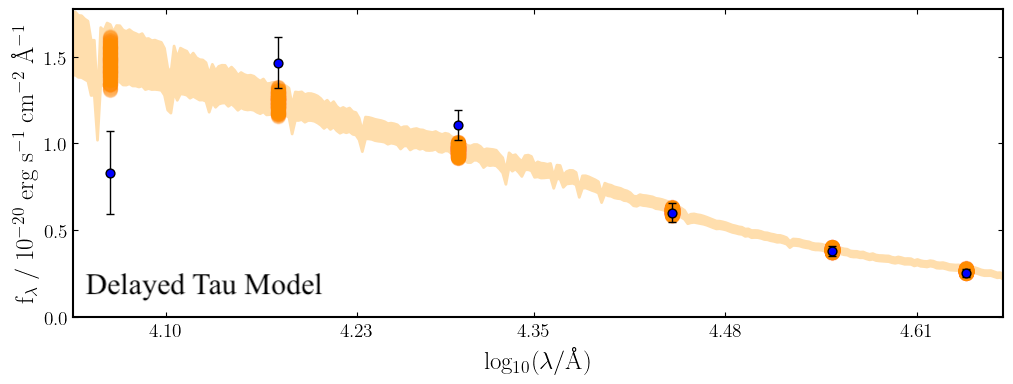}

\caption{
Comparison of the \textsc{bagpipes} fits for the two models. 
\textbf{Top:} Single burst model. 
\textbf{Bottom:} Delayed tau model. 
The plots are the models with all filters. The blue points on the plot are the photometric flux measurements, fitted with the error bars, against the orange shaded feature representing the respective model. The x-axis represents the rest frame wavelength.
}
\label{fig:combined_models}
\end{figure}

\subsubsection{ \textit{Star Cluster SED Fit}
} \label{subsubsec:galacticSED}

 To obtain the star cluster SED fits for the object, we use the \texttt{BAGPIPES} \citep{carnall_2018, carnall_2019} package. \texttt{BAGPIPES} is a Python package that allows for the interpretation of physical properties from photometric and spectroscopic data. \texttt{BAGPIPES} requires the mean system throughput for each of the filters used by JWST's NIRCam \citep{JWSTdocs_NIRCam}. To prepare our data for \texttt{BAGPIPES}, we converted the surface brightness values and their associated errors using the PSF photometry into microjansky [$\mu${Jy}] flux measurements as seen in Table \ref{tab:phot_fluxes_uJy} for use with \texttt{BAGPIPES} fitting. We use the steradian pixel factor from the JWST NIRCam image file to obtain the total steradian correction based on the total pixels used for the photometry. We then identify specific methods to constrain our star cluster SED model fitting. We use all six filters, including the lower SNR F115W filter, for the SED models. We then fit single-burst and delayed tau star formation models using our photometric measurements. Finally, we set the redshift to $z = 1.6045$ based on the host galaxy \citep{lensed_galaxy_redshift}.

\subparagraph{Single Burst Model:}

To probe the source as a compact star cluster, we fit a single-burst model to trace the stars as they form nearly simultaneously \citep{2006ARA&A..44..193B}. We allow the model to vary the stellar population age at $z = 1.6045$, where we define the model as $0 \le t \le 15~\mathrm{Gyr}$; the metallicity varies as $0 \le Z \le 2.5~Z_\odot$. We also fit the model with the Calzetti dust profile, using a uniform prior $0 \le E(B-V) \le 1.0$ for the stellar reddening \citep{calzetti_2000}. The single burst star cluster SED model was run with these parameters, and the results for the star formation history are presented in Table \ref{tab:my_label}. We present the flux vs. wavelength plot in Figure \ref{fig:combined_models}, which demonstrates the photometric flux and error measurements having a high level of agreement with the model itself, as demonstrated by the reduced $\chi^2$ parameters in Table \ref{tab:my_label}. 

\begin{table}[ht]
\centering
\small
\setlength{\tabcolsep}{4pt}
\renewcommand{\arraystretch}{1.3}
\begin{tabular}{@{}lcccc@{}}
\hline
\hline
Model & Age & $\log(M_\star / M_\odot)$ & $Z/Z_\odot$ & Reduced \\
      & [Gyr] &  &  & $\chi^2$ \\
\hline
Single Burst & $2.53^{+1.04}_{-1.07}$ & $9.25^{+0.11}_{-0.13}$ & $0.08^{+0.12}_{-0.05}$ & $5.42$ \\
Delayed Tau  & $2.74^{+0.85}_{-1.18}$ & $9.04^{+0.08}_{-0.13}$ & $0.04^{+0.08}_{-0.03}$ & $9.77$ \\
\hline
\end{tabular}
\caption{Before any lensing correction, we present the best-fit parameters from the Single Burst and Delayed tau models for the age in Gyr, logarithmic stellar mass, metallicity relative to solar, and the reduced \(\chi^2\) from the \textsc{bagpipes} models. The single burst model has 2 degrees of freedom, whereas the delayed tau model has 1 degree of freedom.}
\label{tab:my_label}
\end{table}

\subparagraph{Delayed Tau Model:}
We also use the delayed tau model to examine whether we could obtain a more agreeable fit with our photometric flux values. While extended star formation histories are less physically motivated for compact star clusters, the delayed tau model allows for more flexibility, which serves as a test against the single burst model previously explored \citep{carnall_2018}. As for the single burst model, we allow the model to vary up to the age of the Universe at $z = 1.6045$, defined as $0 \le t \le 5~\mathrm{Gyr}$ in this model, and the metallicity is constrained as $0 \le Z \le 2.5~Z_\odot$ to constrain a tighter fit for the extended star formation histories. We follow the same dust law as the single burst model, defining the shape of the attenuation curve based on the Calzetti dust attenuation model \cite{calzetti_2000}. The stellar reddening is fit as $0 \le E(B-V) \le 1.0$. We once again present these results in Table \ref{tab:my_label}, and the model itself is plotted in Figure \ref{fig:combined_models}.

\subsubsection{Stellar SED Fitting} \label{subsubsec:stellarSED}

Using the photometric flux measurements collected, we fit stellar SED models to the lensed stellar candidate, using a similar method to that described in \cite{2022Natur.603..815W,2022ApJ...940L...1W,2023ApJ...944L...6M}. We fit the SED as a single star using a grid of stellar atmosphere models from \cite{Lejeune1997}, allowing the effective temperature $T_{\textrm{eff}}$ and the magnified bolometric luminosity $\mu L_{\textrm{bol}}$ to vary. We allow the effective temperatures of the model to vary over a wide range, specifically as $0~\mathrm{K} \le T_\mathrm{eff} \le 20000~\mathrm{K}$. We also vary the the surface gravity as $0 \leq \log(g) \leq 0.5$, and set the metallicity to $[\textrm{M}/\textrm{H}]=0$ ($Z = Z_\odot$), finding that neither of these parameters is well constrained by our photometric data. We account for dust attenuation using a \cite{calzetti_2000} dust attenuation model, with $A_V$ optimized during the fitting process. Best-fit parameters are found using $\chi^2$-minimization.

\begin{figure}
    \centering
    \includegraphics[width=\linewidth]{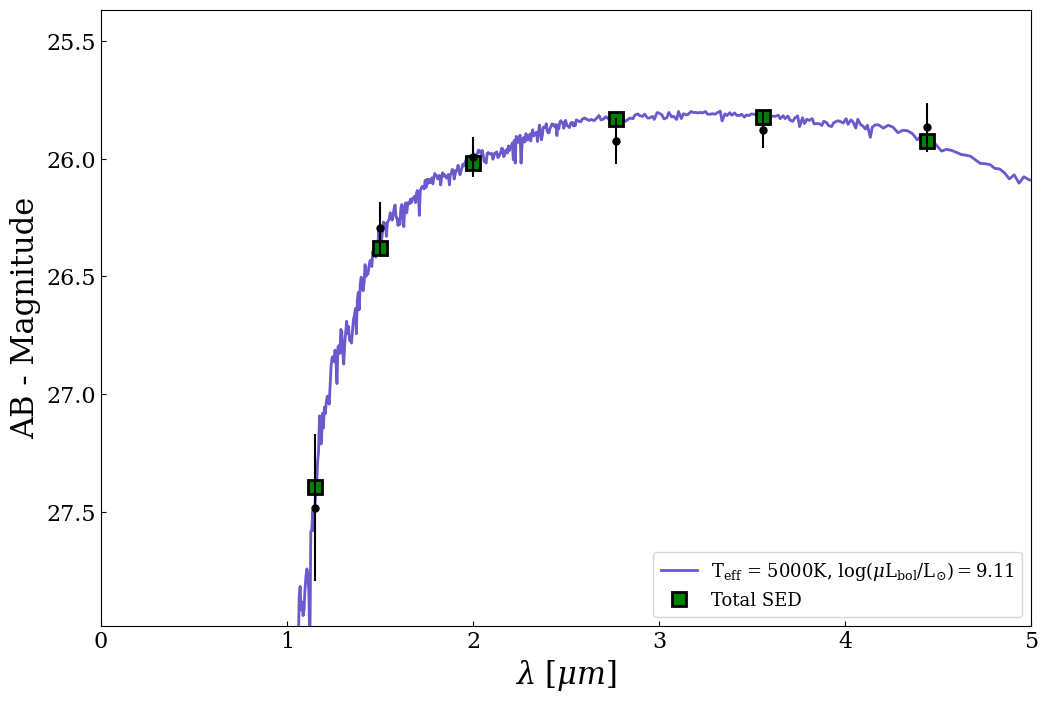}
    \caption{Stellar SED best fit for SGAS1226 with all six filters included. The spectrum is the blue line, with the total SED fits represented as the green boxes, and the black points with error bars are the photometric flux measurements used. The produced effective temperature and luminosity ratio values are stated.}
    \label{fig:All_Filters_Stellar_SED}
\end{figure}

Results of our stellar SED fitting are highlighted in Figure \ref{fig:All_Filters_Stellar_SED}. To estimate uncertainties for the stellar SED fit, we explore a range of \(\chi^2\) minimization based on the combination of $T_\mathrm{eff}$, bolometric luminosity, and surface gravity parameters. We set a cutoff for the reduced \(\chi^2 \leq 12\) and output the associated parameters. This range of parameters is shown in Table \ref{tab:chi2_params}. Thus, we obtain a reasonable range of effective temperatures and bolometric luminosities to constrain our results based on our minimization efforts.

\begin{table}[ht]
\centering
\renewcommand{\arraystretch}{1.15}
\begin{tabular*}{\columnwidth}{@{\extracolsep{\fill}}cccr@{\extracolsep{0pt}.}l@{}}
\hline
\hline
$T_{\mathrm{eff}}$ (K) & $\log(\mu L_{\mathrm{bol}}/L_\odot)$ & $\log g$ & \multicolumn{2}{c}{Reduced $\chi^2$} \\
\hline
4750 & 9.09 & 0.0 & 10&92 \\
4750 & 9.10 & 0.5 & 10&82 \\
5000 & 9.11 & 0.0 & 2&42 \\
5000 & 9.11 & 0.5 & 2&34 \\
5250 & 9.13 & 0.0 & 3&59 \\
5250 & 9.13 & 0.5 & 3&17 \\
5500 & 9.15 & 0.0 & 11&867 \\
5500 & 9.15 & 0.5 & 10&59 \\
\hline
\end{tabular*}
\caption{Fitted range of stellar parameters for SED model for reduced \(\chi^2 \leq 12\), sorted by increasing $T_\mathrm{eff,1}$. The stellar SED fits have two degrees of freedom.}
\label{tab:chi2_params}
\end{table}

    The key parameters identified for the stellar SED fit are the ranges of the $T_\mathrm{eff}$ for the star and the bolometric luminosity $\log(\mu L_{bol}/L_\odot)$. We further constrain the effective temperature and bolometric luminosity based on the minimization of the reduced \(\chi^2 \leq 12\) in Table \ref{tab:chi2_params} where we obtain ranges of \(4750~\mathrm{K} \leq T_{\rm eff} \leq 5500~\mathrm{K}\) and \(9.094 \leq \log(\mu L_{bol}/L_\odot) \leq 9.151\) respectively. Given the parameters for the stellar model, the optimal parameters had an output of an effective temperature of $T_\mathrm{eff} = 5000^{+500}_{-250}~\mathrm{K}$, with a bolometric luminosity $\log(\mu L_{bol}/L_\odot) = 9.11^{+0.04}_{-0.02}$. 

\begin{figure}
    \centering
    \includegraphics[width=\linewidth]{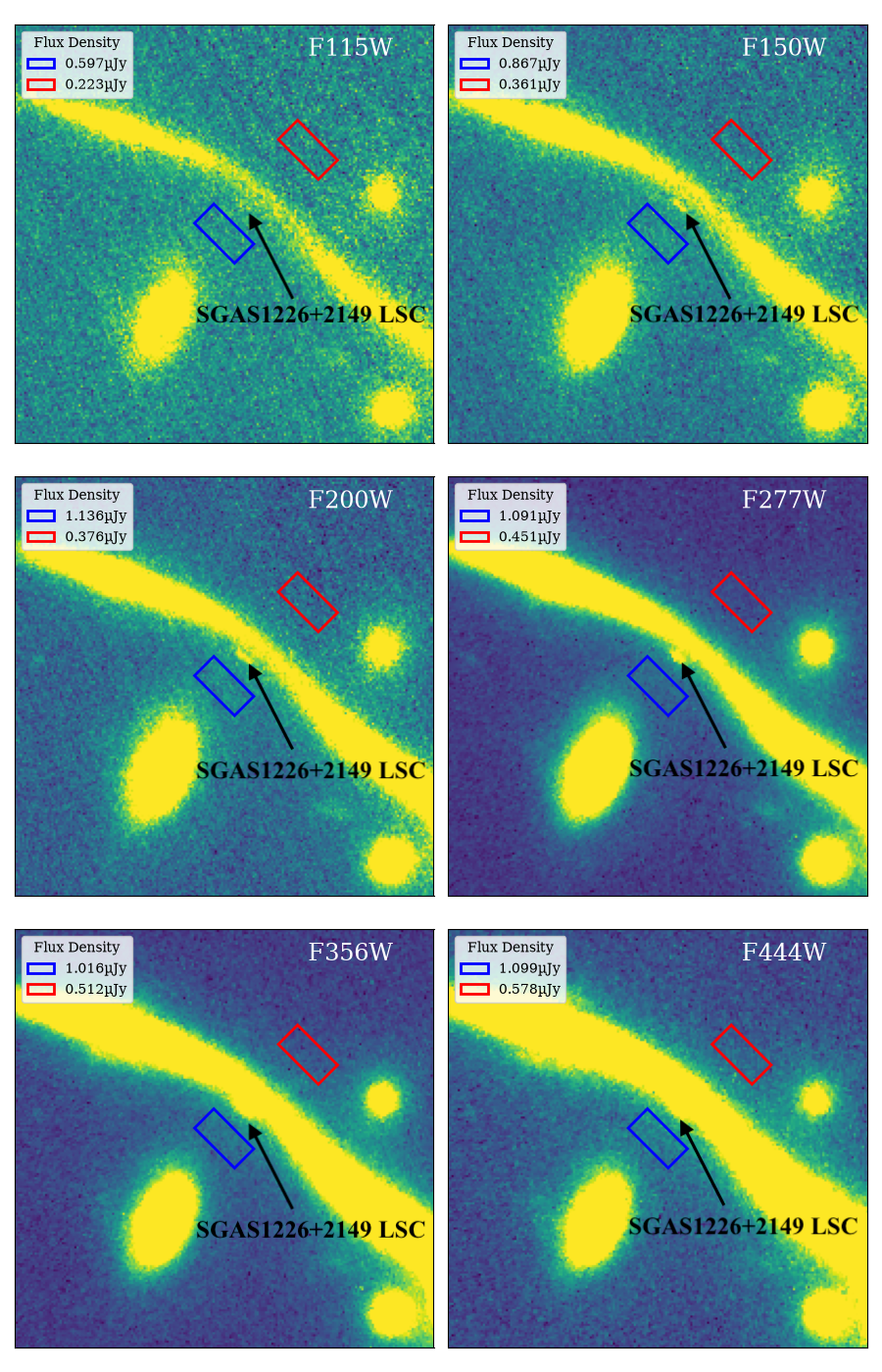}
    \caption{The lensed stellar candidate and two apertures across all filters. The filter is specified on the top right of each image, while the flux density measured inside each aperture is listed on the top left. The apertures are used to calculate the intra-cluster light. We average the measurements from two apertures on either side of the candidate to minimize the effect of the stray light from nearby galaxies.}
    \label{fig:aperture_all_filters}
\end{figure}

\subsection{Magnification Probability Distribution \label{sec:mag_pdf}}

An effective method used to understand the effect that microlensing has on the observed flux is to characterize the likelihood of magnification using analytical methods, such as those described in \cite{palencia_2024}. 
The authors derived a series of analytical expressions to describe the probability of magnification by running an extensive number of simulations. This method allows us to overcome the need for precise modeling of microlens interactions near the caustic curve, which can be computationally intensive, especially for highly magnified sources. To assist with these calculations, we use $\texttt{M$\textunderscore$SMiLe}\footnote{\url{https://github.com/ChemaPalencia/M_SMiLe}}$. 
$\texttt{M$\textunderscore$SMiLe}$ computes the probability of magnification for events undergoing microlensing in strongly lensed galaxies.
The calculations require three key observables: 
\begin{enumerate}
    \item the source redshift $z_s$ and the lens redshift $z_d$.
    \item the surface mass density of the microlenses $\Sigma_{*}$.
    \item and the macro-model magnification $\mu_m$ of the microlensing event broken down into its radial $\mu_r$ and tangential $\mu_t$ components.
\end{enumerate} 
We know from \cite{lensed_galaxy_redshift} that the lens redshift is $z_d=0.4358$ and the source redshift is $z_s=1.6045$. The following subsections describe the calculation of the microlens surface mass density, and the radial and tangential magnification in detail.

\begin{figure}
    \centering
    \includegraphics[width=\linewidth]{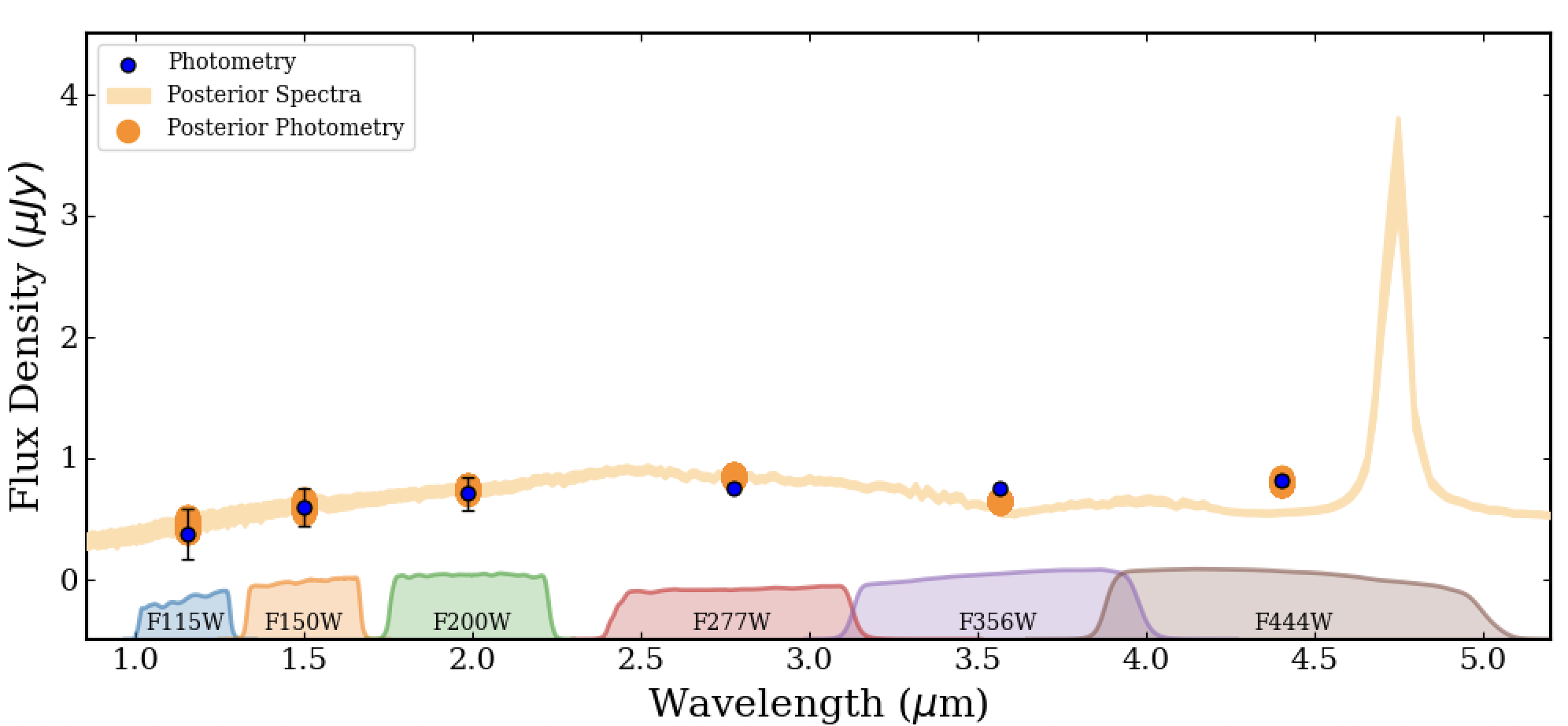}
    \caption{The calculated photometry for the intra-cluster light along with the transmission curves for each filter. Uncertainties in the three reddest filters have been included; however, they are very small. We employ \texttt{BAGPIPES} to calculate the posterior photometry and spectroscopy, which is shown along with $1\sigma$ variations. We constrain the stellar mass of the microlenses using this posterior distribution.}
    \label{fig:posterior_spectrum}
\end{figure}

\subsubsection{Microlens Surface Mass Density \label{subsec:surface_mass_density}}

We constrain the ICL using two rectangular apertures on either side of the critical curve near the microlensing event, as seen in Fig. \ref{fig:aperture_all_filters}, to minimize the stray light from the nearby features. 
Each aperture has a height and width of $0.39''$ and $0.81''$, respectively. 
To disentangle the faint glow of the ICL from the background, we placed 10 apertures throughout the NIRCam image for each filter. 
We find the background photometry to be an order of magnitude lower than the ICL photometry. As an exercise, we check for any correlation between the background apertures by varying the placement of the apertures across 1, 2, and 4 detectors (or quadrants) of the short-wavelength (or long-wavelength) filters. We find that the calculated background light is consistent in all three cases. We are confident that the calculated photometry reflects the light from the microlensing population. An interesting observation is that the uncertainties in the short-wave filter are larger than the uncertainties in the long-wave filters by a factor of 4-7. This can be seen in Fig. \ref{fig:posterior_spectrum}. Part of this difference can be attributed to the fact that 1 long-wave pixel is equivalent to 4 short-wave pixels, which introduces a factor of 2 improvement for the long-wave uncertainties for point sources of similar brightness. Additionally, resampling the long-wave filter data from their native pixel size of $~0.063''$ to $0.03''$ may introduce an additional factor of 1.5-2.

To calculate the stellar mass of our microlenses, we fit the background-subtracted photometry using \texttt{BAGPIPES} \citep{carnall_2018, carnall_2019}. As shown in \cite{mobasher_2015}, pan-chromatic photometry is generally sufficient to estimate basic physical properties such as stellar mass. We used a delayed exponentially declining SFH model and the \cite{calzetti_2000} dust attenuation model. In total, the model has 5 free parameters:
age, mass formed, metallicity $Z$, $\tau$, and dust attenuation $A_{V}$. We choose a Gaussian prior with $\mu=2.0$ and $\sigma=1.0$ for $Z$ and another with $\mu=0.5$ and $\sigma=0.3$ for $A_{V}$. 
We let the other parameters vary freely, only setting limits on the posteriors to exclude non-physical values. Additionally, we set the redshift to $z=0.4358$.
\texttt{BAGPIPES} fits a series of Simple Stellar Population (SSP) models from \cite{Bruzual_and_Charlot_2003}. It explores the parameter space to find the best set of parameters that explain the supplied photometry. Therefore, we can predict the stellar mass and provide $1\sigma$ statistical uncertainties using the MCMC chains from the posterior.
The posterior spectroscopy and photometry are shown in Fig. \ref{fig:posterior_spectrum}. All parameters are well constrained. The models predict a stellar population Age = $1.6_{-0.6}^{+0.8}$ Gyr, $Z=0.8_{-0.4}^{+0.8}Z_{\odot}$, $\tau = 7.9_{-4.0}^{+3.5}$, and $A_{V}=1.25_{-0.2}^{+0.2}$. The predicted stellar mass is $M = 1.3_{-0.4}^{+0.3} \times 10^{8} M_{\odot}$.
The microlens surface mass density is the ratio between the stellar mass and the physical size of the aperture.
To derive the physical size of the apertures, we need a measure of the angular diameter distance $D_A$ at the lens redshift \citep{Hogg_1999}. Using $\texttt{astropy.cosmology}$, we find that the angular diameter distance is $D_A = 1.166 \times 10^{3}$ Mpc at $z_{s} = 0.4358$, giving us a microlens surface mass density of $\Sigma_* = 13.0_{-4.2}^{+3.2} $ M$_{\odot}$ pc$^{-2}$.

\begin{figure*}
    \centering
    \includegraphics[width=0.99\linewidth]{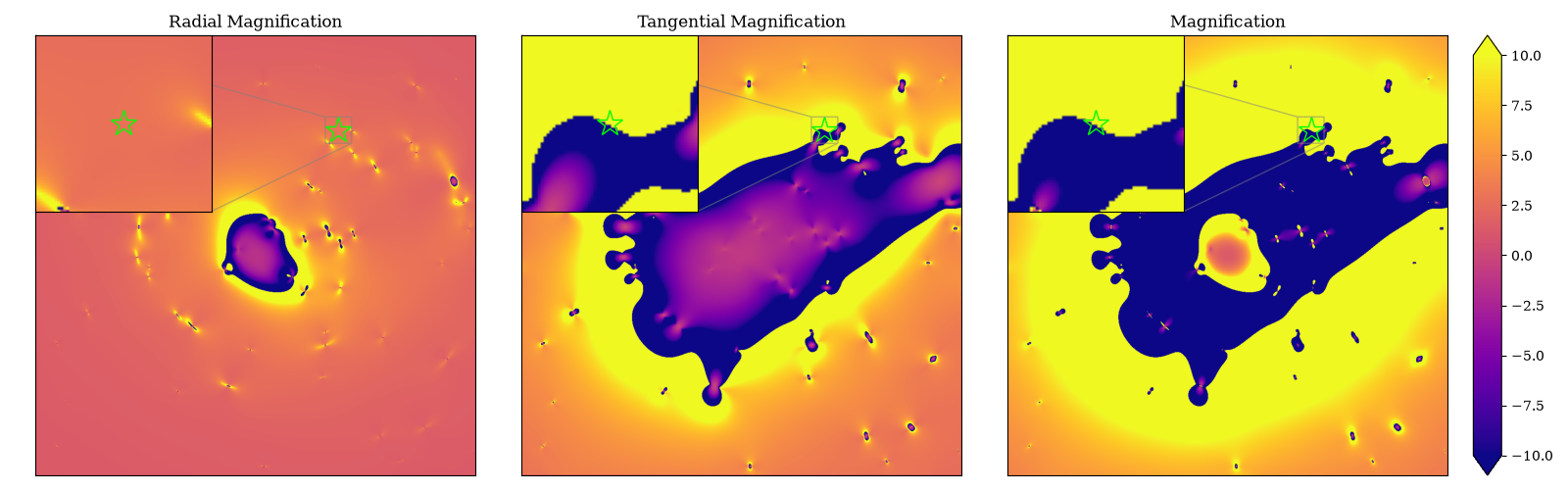}
    \caption{The lens models for the galaxy cluster SDSS J1226+2149 from \cite{sharon_2022}. The magnification event is highlighted in light green. The tangential magnification seems to dominate this system. The radial magnification are nearly constant around the lensing event, as highlighted in the zoom-in image, since it is far from the radial critical curves. }
    \label{fig:lens_models}
\end{figure*}

\subsubsection{Magnification\label{subsec:mag_calc}}

The lens models were made using $\texttt{Lenstool}$ from HST data observed with ACS/F814W and ACS/F616W filters. $\texttt{Lenstool}$ explores the parameter space and finds a set of values that best explain the observations. 
The modeling is described in \cite{sharon_2022} and the lens models themselves can be found in the MAST archive$\footnote{https://archive.stsci.edu/hlsp/templates}$. 
The deliverables for this cluster core include 126 lens models, which consist of one best-fit model with the rest being `range' files. Each range file represents a parameter set 
drawn from the MCMC sampling of the parameter space and is used to determine the statistical uncertainties in our calculations. 
The TEMPLATES deliverables include magnification maps and deflection maps in the x- and y-directions. However, as mentioned previously, $\texttt{M\textunderscore SMiLe}$ requires the macro-model magnification 
broken down into its radial and tangential components. We can reproduce these maps, shown in Fig. \ref{fig:lens_models}, from the deflection files. Next, we used $\texttt{reproject}$ to align the lens models' World Coordinate System (WCS) with the NIRCam images, choosing the interpolation method to quickly align over 300 files.

The interpolation can introduce large variations while resampling, especially close to the critical curve. To accurately calculate the magnification near the critical curve, we use the expression:
\begin{equation}
    \mu = \frac{\mu_0}{D_{\text{crit}}}
\end{equation}
where $D_{\text{crit}}$ is the distance to the critical curve in arcseconds and $\mu_0$ is a constant that depends on the slope of the lens potential \citep{2019A&A...625A..84D}. We calculate $\mu_0$ using the method described in \cite{2022Natur.603..815W}, calculating the slope of the linear fit to the inverse magnification as a function of distance near the critical curve. Using this 
slope method, we measure $\mu_0$ for the tangential magnification to be $\mu_0=10.4_{-0.8}^{+0.9}$ arcsec$^{-1}$. The uncertainties are calculated from the `range' files. For $D_{\text{crit}}$, we measure the distance between the two point sources identified in the photometry described earlier. Since the critical curve is expected to be at the midpoint of these two points, we take half the value to calculate $D_{\text{crit}}=0.05931''$. Taking the ratio of these two quantities, we calculate $\mu_t=174 \pm 14$. The radial magnification calculation does not require the use of the slope method, as the lensing event is much further away from the radial critical curves, as shown in Fig. \ref{fig:lens_models}, and exhibits a near-constant value 
in the region around the lensing event. Therefore, resampling introduces minimal variation, and we can use the lens model values as is, calculating 
the radial magnification to be $\mu_r=2.8_{-0.2}^{+0.2}$.

\begin{figure}
    \centering
    \includegraphics[width=\linewidth]{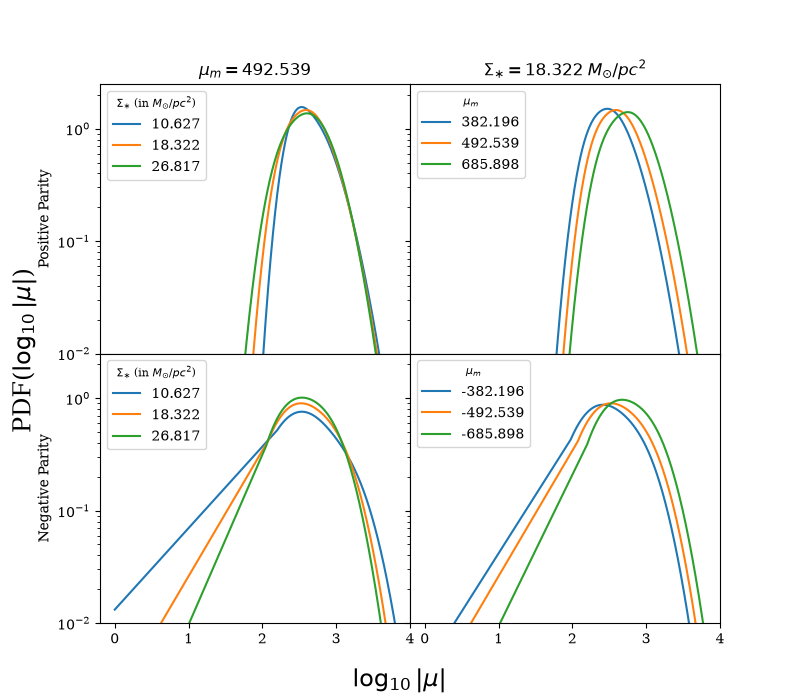}
    \caption{Probability of Magnification for a set of models. We vary the surface mass density $\Sigma_*$ and the macro-model magnification $\mu_m$ to see how the models react. We observe that the models do not show too much variation since they are all in the same mass density regime. One visible difference is the existence of a low-magnitude ``Tail'' for the negative parity. This is consistent with the existence of a faint counter-image. Taking the mean of each distribution, we find that the magnification lies in the range $\mu \in [167, 878]$.}
    \label{fig:mag_pdfs}
\end{figure}

\section{Results \& Discussion} \label{sec:results&discussions}

\subsection{Photometry - SED Fitting} \label{subsec:photSED}
We will first examine the implications of our photometric SED results for both the star cluster and stellar models, and then examine how lensing probes the characterization of this point source. 

\subsubsection{Star Cluster and Stellar SED Model Discussion}

With the \texttt{BAGPIPES} package, we produce the stellar cluster spectral energy distribution (SED) fits to determine the physical characteristics of the lensed source. We present two main models: the single burst model and the delayed tau model, with their respective outputs in Figure \ref{fig:combined_models}. These models provided the best fits for our photometric results. The output parameters for these models are stated in Table \ref{tab:my_label}. This table highlights the potential age, stellar mass, metallicity, and the reduced chi-squared for each model. We identify that the single burst model is slightly preferred due to the greater confidence in the model parameter outputs implied by the reduced chi-squared for the model of $ \chi^2_{\rm single\_burst} = 5.42$. From the two models, we focus on parameters of the magnified stellar mass range of $ 9.04^{+0.08}_{-0.13} \lesssim \log(M_\star / M_\odot) \lesssim 9.25^{+0.11}_{-0.13}$ for the single burst and delayed tau model, respectively. Prior to the magnification correction discussed in Section \ref{subsec:natureofmicrolensing}, we observe that the high stellar mass could represent an evolved star cluster object. To get a demagnified mass, we normalize this by $\mu_{\rm tot}$, to get a demagnified mass of about $6.44^{+0.08}_{-0.13} \lesssim \log(M_\star / M_\odot) \lesssim 6.65^{+0.11}_{-0.13}$. This may imply that SGAS1226+2149 may be behind a more smoothly distributed mass, which serves as the lens \citep{2020MNRAS.495.3192D}.

Next, our stellar SED results are presented in Figure \ref{fig:All_Filters_Stellar_SED}, where we have both the total SED fit, effective temperature, and the logarithmic bolometric luminosity in solar luminosities. We fit the stellar SED profile for this point source based on our photometric flux measurements.  The model presented the best fit parameters as $T_\mathrm{eff} = 5000~\mathrm{K}$ with an empirically constrained range of \(4750~\mathrm{K} \leq T_\mathrm{eff} \leq 5500~\mathrm{K}\), $\log(\mu L_{bol}/L_\odot)) = 9.11$ with a constrained range of \(9.09 \leq \log(\mu L_{bol}/L_\odot) \leq 9.15\), and $\text{log(g)} = 0.5$. This model also showed a reduced $\chi^2 = 2.34$, lower than even the single burst model we previously fit. Using the spectroscopic redshift of SGAS1226+2149 of $z = 1.6045$, we constrain the stellar SED model parameters to characterize the source as either a lensed star, a single boosted star over star cluster light, or a star cluster. With these stellar SED results, we can assume that the candidate point source object is not a main-sequence star, as $\log(\mu L_{bol}/L_\odot) = 9.11^{+0.04}_{-0.02}$ is quite high.

Comparing the star cluster SED models with the stellar SED fits, we determine that the reduced $\chi^2$ minimization of the stellar SED fit, along with the more consistent physical measurements as compared to the star cluster SED, favors the stellar SED model. These results provide insight into the physical characteristics of the lensed candidate that may fit the profile of a lensed star. In the subsequent Sections \ref{subsec:microlensing} and \ref{subsec:natureofmicrolensing}, we present the consideration of the microlensing analysis with the SED model data to aid in the specific object characterization of the lensed point source. 

\subsection{Microlensing} \label{subsec:microlensing}
We produce magnification probability density functions (PDFs) using $\texttt{M\textunderscore SMiLe}$ to quantify the effect of microlensing. These models calculate the likelihood of a point source having different magnifications based on the measured physical values.
As shown in Fig. \ref{fig:mag_pdfs}, we vary the macromodel magnification $\mu_m$ and the surface mass density $\Sigma_*$ within its uncertainties to study how the models 
change with these parameters. 

The models do not appear to vary drastically with either parameter and are consistent with each other. The behavior of the microlensing population can be split into two distinct regimes. It is the ratio between the effective surface mass density $\Sigma_{\text{eff}}=\mu_t \Sigma_{*}$ and the critical surface mass density $\Sigma_{c}$, a value intrinsic to the lensing system, that determines the regime. This distinction is important because the two regimes, which transition at $\Sigma_{\text{eff}}/\Sigma_{c} \approx 0.5$,  display different physical properties, and therefore the statistics that govern their magnifications exhibit different behaviors \citep{palencia_2024}. The lowest sigma ratio we calculate among the different models is $\approx 0.8$, placing us well into the medium-high surface mass density regime. This explains the consistency of the models and shows that we are studying a dense system even within the uncertainties.

Physically, the parity tells us the side of the caustic curve on which the image lies. The results show that the negative parity image has a much larger ``Tail'' in the lower magnification regime than the positive parity image. This reduces the overall magnification of the counter-image. The average expected value among positive parity models is $\mu \approx 429$, while it is $\mu \approx 312$ among negative parity models. This result agrees with our observation of a much fainter counter-image very close to the image. Taking the average expected value across all models, we calculate an average magnification $\mu \approx 370$. To provide $1\sigma$ uncertainties, we calculate the variance for each model. We find that on average the magnification lies in the range $\mu \in [167, 878]$. 

\subsection{Lensed Star or Star Cluster?} \label{subsec:natureofmicrolensing}
The asymmetrical brightness of the ``Central'' and ``Tail'' features suggests that the microlensing event is a lensed star. The microlensing analysis supports this; the negative parity PDFs have a much larger low-magnification ``Tail'' and a lower expected value than the positive parity PDFs. It is therefore plausible that the object is a lensed star undergoing a magnification event. 

To determine the type of star, we compared stellar evolutionary models with the observed properties of the candidate to estimate its mass. Assuming a total magnification $\mu \approx 400$ along with the luminosity $\log(\mu L_{bol}/L_\odot) = 9.11$ derived from the SEDs, we calculate a de-lensed luminosity $\log{(L/L_{\odot})} \approx 6.5$. At a surface temperature $T_\mathrm{eff} = 5000^{+500}_{-250}~\mathrm{K}$, we expect to find the brightest K-type or dimmest G-type stars, but a delensed logarithmic luminosity of 6.5 is still too luminous for the most massive hypergiants. Compared to the BoOST models \citep{boost_models}, we find that a star with this luminosity would have mass $M_*\in(140M_{\odot}, 160M_{\odot})$. Although such a star is theoretically possible, most models only produce such massive stars at very low metallicities \citep[e.g.,][]{Vink2018}. Additionally, the BoOST models that produce the brightest stars usually have a low metallicity. Our best BAGPIPES model (single burst) finds metallicities in the range $0.01-0.20 ~Z_{\odot}$ which could support this scenario, albeit with caution as there are considerable degeneracies with this fitting. However, if the star is drawn from a stellar population that is 2 Gyr old as predicted from the star cluster SED fits, it is unlikely that any massive stars would still be present. However if the observed point source is a lensed star drawn from the larger lensed galaxy with some ongoing star formation, the high mass would be plausible. Another way to ease this tension would be to raise the predicted magnification, thus reducing the delensed luminosity. The likelihood that the magnification $\mu > 2000$ varies from $1\%-5\%$ depending on the model. This gives us a maximum delensed luminosity $\log{(L/L_{\odot})} \approx 5.8$, resulting in a star in the mass range $M_{*} \in (50 M_{\odot}, 80M_{\odot})$, a more reasonable result in agreement with other observations \citep{2022Natur.603..815W, 2023ApJ...944L...6M, 2024MNRAS.527L...7F}.

Alternatively, we consider the possibility that the image is a star cluster. The SEDs predict a stellar mass of $\sim 10^{9} M_{\odot}$, which corrected for magnification is $ 2 - 5 \times 10^{6} M_{\odot}$ between the two models. The image is well described by a point source in the image plane. This means that the upper limit for the radius is $1$ pixel, which is about $0.03''$ arcsec for NIRCam. Calculating the angular scale to be 8.6 kpc/arcsec at $z=1.6$, we find that 1 pixel corresponds to a radius of $\sim 256$pc in the image plane. In the source plane, since we are in a highly tangentially magnified regime, the source plane radius will be inversely proportional to the tangential magnification, which gives us a source plane radius of ~1.5 pc. Taking a maximum radius in the image plane to be $1.5$ pc, this would give us a stellar surface density of $ 9 \times 10^{5} - 2.0 \times 10^{6} M_{\odot} \rm pc^{-2}$. Looking through the literature for both young massive star clusters at low- and high-redshift \citep[e.g.,][]{2021MNRAS.508.5935B, 2023ApJ...945...53V} and globular clusters \citep[e.g.,][]{2014MNRAS.443.1151N, 2010MNRAS.401L..19H}, we find that our calculations are within the observed range, albeit at the higher end for both. One can usually rule out star clusters with the asymmetrical brightness of the two images. However, such asymmetry can exist if we consider microlensing. The overall flux of a star cluster can have temporal variability if individual stars have variable flux due to microlensing. \cite{2021MNRAS.501.5538D} showed that a system in the LyC Knot of the Sunburst Arc with convergence $\kappa_{*}= \mathcal{O}(10^{-2})$ and macro-model magnification $\mu_{m}=\mathcal{O}(10-10^2)$ shows $1-2\%$ variation in flux across a wide wavelength range, differing little with IMF slope and metallicity. Additionally, they showed that the probability of a higher fractional variable flux increases with convergence. In the case of the lensed star in SGAS 1226+2149, we report a similar magnification $(\mu \sim 370)$ and a factor of 10 increase in convergence ($\kappa \sim 0.8$). Extrapolating these results, it is plausible that the flux asymmetry we find is the result of a star cluster without a single star boosted to high magnification, although the exact flux variability in this regime likely needs to be investigated.

Another method to induce flux asymmetry for star clusters is the presence of substructure, in the form of dark matter subhaloes, acting as lenses. Substructure lensing, unlike microlensing, does not show flux variability on a timescale of hundreds of years. Subgalactic subhaloes are predicted to be frequently found near critical curves, greatly improving their perturbation effects \citep{2017ApJ...845..118M}. A subhalo of mass $\approx 10^{8}M_{\odot}$ located about $\sim0.4$ arcsec from the critical curve can cause substantial fractional magnification asymmetry at $\sim 0.1$ arcsec. At $\leq 0.1$ arcsec, small subhaloes of mass $\approx 10^{6}M_{\odot}$ are frequent enough to produce a substantial fractional magnification asymmetry. A similar effect is produced by large subhaloes around $\approx 10^{10}M_{\odot}$; however, their number density is so low that having one within 1 arcsec of the critical curve is improbable. Additionally, such a massive subhalo should have a large enough stellar component to be detected by the imaging. The effect of subhaloes $\leq 10^{6}M_{\odot}$ is negligible for sources larger than 1 pc, such as star clusters \citep{2020MNRAS.495.3192D}. Hence, a population of dark matter subhaloes with mass in the range $10^{6}-10^{8}M_{\odot}$ can induce an asymmetry $\geq 10\%$ at $\sim0.1$ arcsec from the critical curve. Subhaloes in the mass range should imprint astrometric effects that can be detected by future JWST observations with long integration times \citep{2018ApJ...867...24D}. 

Finally we consider the scenario that the asymmetrical brightness of these two images, is due to the ``Central'' feature including light from a single, temporarily boosted lensed star in addition to light from an unrelated star cluster. We explore the possibility of the star lying near the caustic in the source plane such that it is projected close to the cluster, where the cluster is magnified less because of its scale. In Section \ref{subsec:photSED}, we see that the star cluster SED fits return a relatively high demagnified stellar mass of $6.44^{+0.08}_{-0.13} \lesssim \log(M_\star / M_\odot) \lesssim 6.6^{+0.11}_{-0.13}$, suggesting that an evolved stellar population contributes to the observed light. This fit seems to be consistent for the fainter image; however, a consideration for the brighter image may be the inclusion of light from a single caustic-crossing star. Examining Table \ref{tab:phot_fluxes_uJy}, it is evident that the F150W flux for the faint, ``Tail'' feature is approximately half as bright as the bright, ``Central'' feature. Therefore, we expect that for a flux that includes half the flux from a star cluster and the other half from a caustic-crossing star, the lensed luminosity of the best-fit star model should significantly drop. To test the effect of this on the luminosity estimate, we halved the fluxes of the brighter feature to constrain a scenario in which half the light comes from the cluster, and then re-run the stellar SED fit. By doing so, we find that $\log(\mu L_{bol}/L_\odot) = 8.81$ as compared to $9.11$ for the initial fit, demonstrating a drop by a factor of $2$. The fitted luminosity scales linearly with the input flux, and therefore, the magnification that is required for a given delensed luminosity should decrease by the same factor. Given that this scenario predicts a lower lensed luminosity for the candidate, we can similarly lower our constraint on the magnification by a factor of 2. Assuming $\mu > 1000$, this once again gives us a maximum delensed luminosity $\log(L/L_{\odot}) \approx 5.8$. However, this time the models predict a likelihood of $8\%-21\%$ of a star in the mass range $M_* \in (50M_{\odot}, 80M_{\odot})$. 

Assuming the cluster provides about half of the ``Central'' feature's flux, we can linearly scale the demagnified mass estimate for a stellar mass range of $6.14^{+0.08}_{-0.13} \lesssim \log(M_\star/ M_\odot) \lesssim 6.30^{+0.11}_{-0.13}$. A star cluster alone is unlikely to explain why the ``Central'' feature is twice as bright as the ``Tail'' feature; microlensing only provides small flux variations since the integrated flux is a sum over many luminous stars. \cite{2021MNRAS.501.5538D} suggests that the variations are on the order of $\sim0.8$--$2.5$\% for a star cluster of mass $\sim10^7 M_\odot$ at $|\mu_{\rm macro}|\sim20$--$50$ which is smaller than the factor-of-two we see. This implies a small number of luminous stars might dominate the flux from the ``Central'' feature, meaning a temporarily boosted star would require extra magnification. For the SGAS J1226+2152 arc, \cite{2020MNRAS.495.3192D} find that the best candidate source for a microlensing event, a singular supergiant, requires a magnification of $|\Delta\mu|\gtrsim600$. Our macro model's magnification is $\mu \approx 400$ where a single star would require $\mu > 1000$ to be bright enough to contribute to half the flux. This corresponds to $\Delta\mu \gtrsim 600$, which is consistent to the threshold found by \cite{2020MNRAS.495.3192D}. This is similar to the boost required for a single-star microlensing event in a comparable arc, therefore making the scenario physically plausible. However, this would still be a rare instance: more commonly observed asymmetries are $\sim10$--$50\%$ and produced by $N\sim10$--$30$ luminous stars that each contribute to the flux as opposed to a single star. We believe that the singly boosted star providing half the flux is possible, but would be strengthened by multi-epoch image testing of the microlensing asymmetry: given a single star being boosted, the brightness of the ``Central'' feature should meaningfully vary over time.

\section{Conclusions} \label{sec:conclusions}

We discovered a microlensing event at $z=1.6$ detected using JWST/NIRCam imaging of SGAS J1226+2152 acquired through the JWST Early Release Science program TEMPLATES. The event was discovered close to the critical curve of the strongly lensed SGAS J1226+2149 ($z=0.4358$). We find that the photometry is best described by two point images with one being significantly brighter than the other, which is evidence of microlensing. 

We apply two SED models to characterize this point source using photometric measurements. We first fit a star cluster SED to determine the stellar mass and metallicity using a single burst and then a delayed tau model. We find the star cluster SED models present a stellar mass of $9.04^{+0.08}_{-0.13} \lesssim \log(\mu M_\star / M_\odot) \lesssim 9.25^{+0.11}_{-0.13}$ before magnification corrections, a demagnified stellar mass range of $6.44^{+0.08}_{-0.13} \lesssim \log(M_\star / M_\odot) \lesssim 6.6^{+0.11}_{-0.13}$ given our total magnification measurements, and $0.04^{+0.08}_{-0.03} \lesssim Z / Z_\odot \lesssim 0.08^{+0.12}_{-0.05}$ for the metallicity as optimized parameters for the single burst and delayed tau models. We then fit a stellar SED model with optimized parameters of $T_\mathrm{eff} = 5000^{+500}_{-250}~\mathrm{K}$, with a magnified luminosity $\log(\mu L_{bol}/L_\odot) = 9.11^{+0.04}_{-0.02}$, consistent with an extremely luminous star.

We used M\textunderscore SMiLe to quantify the extent of microlensing in the image. The microlenses here are the ICL stars, which we constrain using aperture photometry. We calculate the macro-model magnification using the lens models created as part of the TEMPLATES data release. The tangential magnification $\mu_t=174 \pm 14$ is determined using the slope method, while the radial magnification $\mu_r=2.8_{-0.2}^{+0.2}$ is determined directly from the lens models. We study how the models vary with uncertainties in input parameters and report an average magnification $\mu \approx 370$.

We consider multiple scenarios for the microlensing event. First, we consider the event being a lensed star. We derive a delensed luminosity $\log{L/L_{\odot}} \approx 6.5$, which would be an extremely luminous star. Comparing stellar models, we find that this star would have a mass $M_*\in(140M_{\odot}, 160M_{\odot})$, which would be on the higher end of previous observations. One possibility is that the magnification we calculate might be too low, as the models predict a $1\%-5\%$ chance of a magnification $\mu>2000$. This gives us a star with mass $M_*\in(50M_{\odot}, 80M_{\odot})$ and $\log{L/L_{\odot}} \approx 5.8$, a more reasonable result consistent with other observed lensed stars. Alternatively, we consider the possibility that the lensed image is a star cluster. The star cluster SEDs also provide a good fit to the photometry. This is unusual given the flux asymmetry, but can be explained by the presence of dark matter substructure. We show that dark matter subhaloes of mass $10^{6}-10^{8}M_{\odot}$, which would also have astrometric imprints, could explain the results. Similarly, we make the argument for star cluster microlensing by comparing our results with a simpler system, showing that since our system is denser, we should expect larger flux asymmetry. Further observations can help constrain the scenario. Finally, we explore the possibility that this point source is a combination of star cluster light with a temporarily boosted lensed star. We find that a single, boosted star producing half the flux for our observations could be possible. This lowers our calculated luminosity to $\log(\mu L_{bol}/L_\odot) = 8.81$. Similarly, we can lower our constraint on the magnification, predicting a $8\% - 21\%$ chance of a star in the mass range $M_* \in (50M_{\odot}, 80M_{\odot})$. Our model's magnification and single star magnification fitting within the threshold of $\Delta\mu \gtrsim 600$ from a similar investigation of a lensed star in a comparable arc, but would ultimately be a rare instance. Given these results, future multi-epoch imaging would constrain the microlensing variability for this source, and conclusively determine whether it is a lensed star, a star cluster, or a combination of both. 

\section{Acknowledgments}
This work was based on observations taken with the NASA/ESA/CSA JWST. JWST is operated by the Space Telescope Science Institute under the management of the Association of Universities for Research in Astronomy, Inc., under NASA contract no. NAS 5-03127. These observations were taken as part of JWST DD-ERS program 1355. The JWST data analyzed in this paper were obtained from the Mikulski Archive for Space Telescopes (MAST) at the Space Telescope Science Institute. Support for JWST program 1355 was provided by NASA through a grant from the Space Telescope Science Institute, which is operated by the Association of Universities for Research in Astronomy, Inc., under NASA contract NAS 5-03127.
EZ acknowledges project grant 2022-03804 from the Swedish Research Council.

\vspace{5mm}
\facilities{JWST}

\software{\texttt{astropy} \citep{2013A&A...558A..33A,2018AJ....156..123A}, \texttt{BAGPIPES} \citep{carnall_2018,carnall_2019}, \texttt{matplotlib} \citep{Hunter2007}, \texttt{numpy} \citep{harris2020array},  \texttt{pandas} \citep[][]{reback2020pandas, mckinney-proc-scipy-2010}}



\bibliography{sample631}{}
\bibliographystyle{aasjournal}

\end{document}